\documentclass[conference]{IEEEtran} 
\usepackage{amsmath}
\usepackage{amsmath,amssymb,amsfonts,amsthm}
\usepackage{cite}
\usepackage{mathtools}              
\usepackage{bm}   
\usepackage[binary-units=true]{siunitx}
\DeclareSIUnit{\belmilliwatt}{Bm}

\usepackage{graphicx}
\usepackage{dsfont}
\usepackage{subcaption}
\usepackage{comment}
   \usepackage{xcolor}
  \usepackage{booktabs}  

\usepackage{textcomp}
\usepackage[export]{adjustbox}
\usepackage{bbm}
\usepackage{float}
\usepackage{booktabs}
\usepackage{multicol}
\usepackage{xparse}
\usepackage[left=1.62cm,right=1.62cm,top=1.9cm]{geometry}
\usepackage{color,soul}
\usepackage[bottom]{footmisc}
\usepackage[binary-units=true]{siunitx}
\DeclareSIUnit{\belmilliwatt}{Bm}
\DeclareSIUnit{\dBm}{\deci\belmilliwatt}
\DeclareSIUnit[per-mode=symbol,per-symbol=p]{\Bps}{\byte\per\second}

\sethlcolor{yellow}
\usepackage{algpseudocode}

\usepackage{hyperref}

\makeatletter
\def\BState{\State\hskip-\ALG@thistlm}
\makeatother

\IEEEoverridecommandlockouts
\begin{document}

    \title{Joint Information Freshness and Energy Optimization in Energy-Harvesting Digital Twin Networks}

\author{
\IEEEauthorblockN{Hossam Farag\IEEEauthorrefmark{1}\IEEEauthorrefmark{2} and Mikael Gidlund\IEEEauthorrefmark{3}}
\IEEEauthorrefmark{1}Department of Electronic Systems, Aalborg University, Denmark \\
\IEEEauthorrefmark{2} Department of Electrical Engineering, Aswan University, Egypt\\
\IEEEauthorrefmark{3} Department of Computer and Electrical Engineering, Mid Sweden University, Sweden\\ 
Email: hmf@es.aau.dk, mikael.gidlund@miun.se
}
	\maketitle
	\begin{abstract}

Maintaining timely synchronization between physical systems and their digital twins (DTs) is challenging in large-scale wireless sensor networks, particularly when sensors rely on intermittent energy harvesting and contend for shared communication resources. This paper proposes a content-aware random-access framework for energy-harvesting DT networks based on the age of changed information (AoCI). We formulate a long-term optimization problem that jointly minimizes information staleness and energy wasted on collided or redundant transmissions. The proposed framework combines local energy–AoCI eligibility decisions with centrally coordinated access probabilities optimized using an average-reward actor–critic algorithm. A permutation-equivariant neural architecture enables scalable contention-aware access control without requiring instantaneous knowledge of sensors' battery levels or physical states at the BS. Numerical results show that the proposed scheme outperforms an optimized age-threshold slotted ALOHA baseline, reducing average AoCI by $26.4\%$ for a network of 100 sensors. Furthermore, the fraction of wasted transmission attempts remains at or below $20\%$ across the considered energy-harvesting conditions, demonstrating the effectiveness of content-aware random access in improving DT information freshness and energy utilization.
	\end{abstract}
\section{Introduction and Motivation}\label{sec:intro}
Digital Twins (DTs) are envisioned as a key enabler for intelligent applications in 6G networks, providing the technological foundation for a seamless cyber–physical continuum that bridges the physical world with its digital counterpart~\cite{DT-surv2}. A fundamental requirement for realizing DTs is maintaining sufficient synchronization between the physical system and its digital counterpart. Such synchronization relies on the timely acquisition and delivery of measurements from distributed sensors which continuously observe the physical system. Realizing synchronized DTs becomes particularly challenging in large-scale deployments comprising hundreds or thousands of spatially distributed sensors which transmit their observations over a shared wireless medium to a DT hosted on an edge or cloud server~\cite{massive1, massive2}. This creates a fundamental challenge in designing scalable communication mechanisms that efficiently utilize the available channel resources while preserving the timeliness and relevance of the information delivered to the DT~\cite{icc2026}. The challenge is further intensified when the sensor network relies on energy harvesting (EH) to support long-term, maintenance-free operation in applications where battery replacement or regular maintenance is prohibitively expensive or operationally infeasible~\cite{extreme1, extreme2}. Hence, uncoordinated transmissions may result in frequent collisions as the number of active sensors increases, leading to unsuccessful updates, wasted harvested energy, and prolonged periods during which the DT operates with outdated information. the Age of Information (AoI)~\cite{AoI-def}, defined as the time elapsed since the most recent data update at a destination, has been used widely to measure DT consistency and determine state estimation accuracy~\cite{AoI-DT}. Existing studies have investigated AoI-aware update scheduling in DT systems to minimize the staleness
of the information available at the DT~\cite{AoI-DT1, AoI-DT2, AoI-DT3}. Moreover, the tradeoff between information freshness and energy
availability has been extensively investigated in
energy-constrained wireless sensing networks. The interplay between update
freshness and energy expenditure was explicitly studied
in~\cite{AoI-E1}, while the impact of transmission
failures and feedback on energy-constrained AoI minimization
was investigated in~\cite{AoI-E2}. More recently, learning-based approaches have been explored
to jointly optimize AoI and energy consumption in dynamic wireless networks~\cite{AoI-RL1, AoI-RL2}.

Although AoI captures temporal staleness, it disregards the content carried by the updates and the current knowledge at the receiver and thus fails to reflect whether these updates convey new information about the monitored physical process. This distinction is especially consequential for DT applications, where the ultimate objective is to maintain an accurate representation of the physical system rather than simply maximize the frequency of received updates. In contrast, the Age of Changed Information (AoCI)~\cite{AoCI} has been introduced to capture semantic freshness by distinguishing informative updates from redundant ones, which is particularly relevant for DT systems. Unlike conventional AoI, which decreases upon successful reception of a fresh update regardless of its content, AoCI decreases only when the newly received update contains information different from that of the previously received update~\cite{AoCI}. By distinguishing between updates that reveal previously unreported changes and those that repeat already received information, AoCI provides a meaningful basis for designing communication strategies that prioritize the delivery of informative measurements and avoid unnecessary expenditure of communication and energy resources. The authors in~\cite{AoCI} derived an update policy that minimizes the weighted sum of AoCI and transmission cost. However, their analysis is restricted to a single-sensor system and therefore does not account for multiuser contention or energy-harvesting constraints. In~\cite{icc2026}, the authors adopted AoCI for DT synchronization and proposed a framework combining learning-based DT deployment with threshold-based update scheduling. Nevertheless, although multiple physical devices are considered in the deployment problem, the update scheduling policy is optimized independently for each physical twin–DT pair, without explicitly addressing contention among energy-constrained sensors sharing a wireless channel. To the best of our knowledge, AoCI-aware random access that jointly accounts for energy harvesting and multi-user contention in large-scale sensor networks remains unexplored.

 This work investigates the design of an AoCI-aware random access framework for DT networks comprising EH-powered sensors communicating over a shared wireless channel. Unlike existing approaches that optimize the update process of
individual sensors, we consider the coupled effects of information
freshness, energy availability, and multiuser contention. Specifically, we formulate a long-term average-cost optimization
problem that jointly minimizes AoCI and energy wasted on collided
or redundant transmissions, rather than penalizing energy
consumption indiscriminately. To this end, we develop a two-level access mechanism combining local energy–AoCI eligibility decisions with BS-coordinated access probabilities, optimized through an average-reward actor–critic algorithm. A permutation-equivariant architecture enables scalable contention-aware coordination without requiring instantaneous knowledge of sensors' battery levels or physical states at the BS. Simulation results show that the proposed scheme reduces average AoCI by $26.4\%$  in a network of 100 sensors demonstrating improved information freshness and energy utilization.

The rest of the paper is organized as follows.
Section~\ref{system-model} describes the system model and Section~\ref{proposed} introduces the optimization problem and the proposed access policy.
Performance evaluation are presented in Section~\ref{results}, and finally
Section~\ref{sec:conclusions} concludes the paper.

\section{System Model}
\label{system-model}
\begin{figure}[t!] 
		\centering
		\includegraphics[width= 1\linewidth]{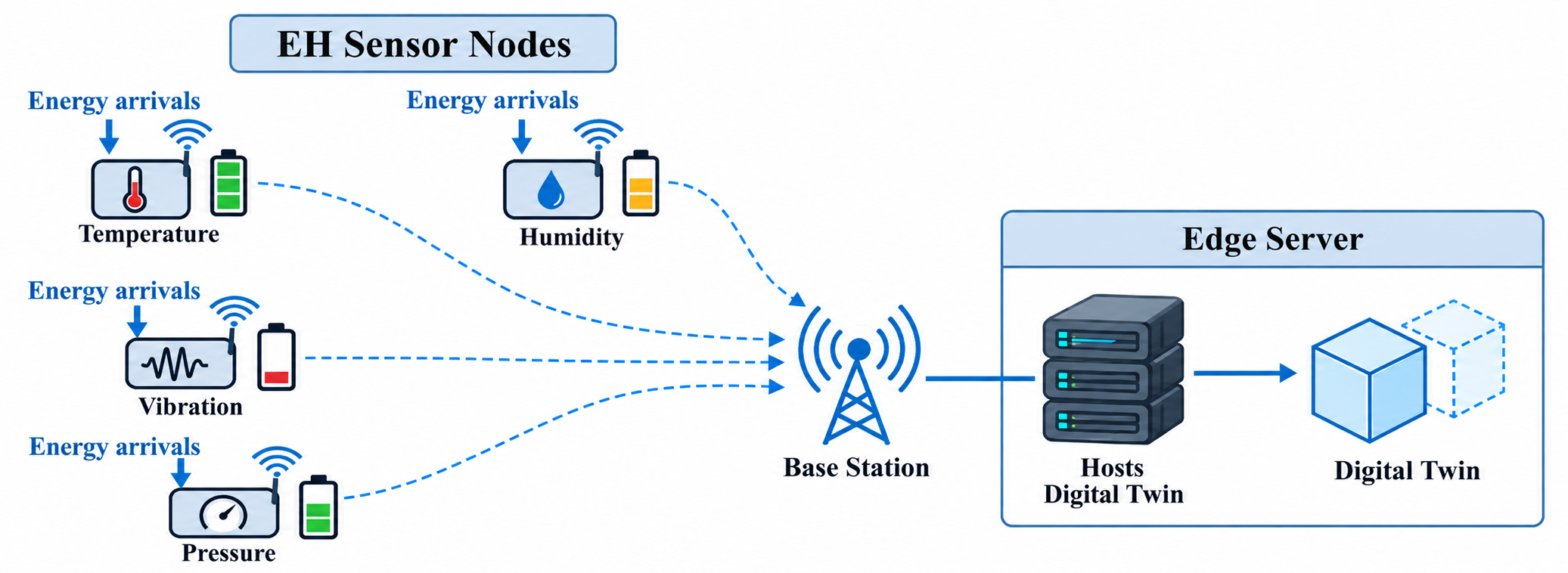} 
		\caption{Illustration of the DT network considered in this work. Each energy-harvesting sensor is equipped with a battery and is subject to independent energy arrivals. Updates are sent to a central server that hosts the DT.\label{network}}
	\end{figure}

We consider a DT network as illustrated by Fig.~\ref{network} comprising $N$ EH sensors, indexed by the set $\mathcal{N}=\{1, ..., N\}$ in which each sensor observes a physical process and reports its measurements over a shared channel to an edge server that hosts the DT and is co-located with a base station (BS). Time is divided into slots of equal duration, indexed by $t\in \{0, 1, ....\}$. Each sensor $i\in\mathcal{N}$ decides to transmit in each time slot following the access policy introduced in Section~\ref{proposed}. We define $a_i(t)\in\{0, 1\}$ as the indicator of the action of sensor $i$ in time slot $t$ with $a_i(t)=1$ if sensor $i$ decides to sample and transmit an update in slot $t$ and $a_i(t)=0$ otherwise. We consider a collision channel model where transmission fails when two or more sensors transmit in the same time slot. Let $u_i(t)\in\{0, 1\}$ be the indicator of the outcome of the transmission of sensor $i$ in slot $t$, with $u_i(t)=a_i(t) \prod_{j\in\mathcal{N}\setminus\{i\}} (1-a_j(t))$. The BS broadcasts an acknowledgment (ACK)
at the end of each slot. Each update packet carries, in addition to the
measurement, the residual battery level of the transmitting sensor, which adds
only $\lceil \log_2(B_{\max}+1)\rceil$ bits. Consequently, the BS does not
observe the instantaneous battery levels $B_i(t)$. It only knows the level
reported in the most recent successful update of sensor~$i$, denoted by
$\hat{B}_i(t)$, which is outdated by $\delta_i(t)$ slots. Since then, the actual
level has increased through harvesting 
and may have decreased through unacknowledged (collided) attempts, neither of
which the BS observes. Conversely, sensor~$i$ is the only source that
updates the $i$th component of the DT, and it is informed of the outcome of each
of its attempts. It can therefore track $\delta_i(t)$ and $\Delta_i(t)$
(defined in Section~II-B) locally by storing the content of its last
acknowledged update. Hence, each sensor has perfect knowledge of its own energy
and age state, whereas the BS has only a delayed, partial view of the
network state.

\subsection{Energy  Model}
\label{subsec:energy_model}
Each sensor $i$ is equipped with an EH unit and a rechargeable energy storage
device with finite capacity $B_{\max}$. Let $B_i(t)$
denote the energy stored at sensor $i$ at the beginning
of time slot $t$. The energy arrival process $H_i(t)$ is independent across  sensors and follows a Bernoulli distribution, i.e., $H_i(t) = 1$ with probability $\eta$ and $H_i(t) = 0$ with probability $1-\eta$. Each transmission attempt consumes a fixed amount of
energy $E$.
Furthermore, a minimum energy reserve $B_{\min}$ is
maintained to support the sensor's essential operations.
Consequently, sensor $i$ is permitted to transmit only
when
\begin{equation}
B_i(t) \geq E + B_{\min}.
\label{eq:energy_constraint}
\end{equation}
The evolution
of its stored energy is expressed as
\begin{equation}
B_i(t+1) =
\min\left\{B_i(t)+H_i(t),B_{\max}\right\}
-a_i(t)E,
\label{eq:battery_evolution}
\end{equation}
where $a_i(t)=1$ indicates a transmission attempt and
$a_i(t)=0$ otherwise. The transmission decision must
satisfy \eqref{eq:energy_constraint}, ensuring that
the stored energy never falls below $B_{\min}$.
\subsection{AoCI Model}\label{proposed}
At time slot $t$, we denote $U_i(t) = \max \{ g_{i,k} \mid d_{i,k} \leq t \}$ as the generation time of the latest delivered update by sensor $i$ to the DT server, where $g_{i,k}$ and $d_{i,k}$ represent the generation and delivery time instants of update $k$, respectively. Denoting $\delta_i(t)$ as  the instantaneous AoI of sensor $i$ at the beginning of slot $t$, then we have
\begin{equation}
\delta_i(t) = t - U_i(t).
\label{eq:aoi}
\end{equation}
AoI only captures temporal staleness, where the value of $\delta_i(t) $ resets upon every successfully received update. As mentioned earlier, this could lead to redundant update transmission and waste of network resources when a newly received update does not modify the state of the DT. To overcome this limitation, we adopt the AoCI metric, which accounts for both the timing  and the content of updates.  Let $n_i(t) = \max \{ k \mid d_{i,k} \leq t \}$ denote the index of 
the most recent update received by the DT up to time slot $t$. Let $Y_{i,j}$ represent the physical state encapsulated in update $j$, so that $Y_{i,n_i(t)}$ corresponds to the most recent state delivered to the twin. Define $q_i(t) = \max \{ j \mid Y_{i,j} \neq Y_{i,n_i(t)}, \, d_{i,j} \leq d_{i,n_i(t)} \}$ as the index of the last successfully received update that contained different information from $n_i(t)$. Note that all the update packets that have been
successfully received after $q_i(t)$ have the same content as the latest one received. Then, AoCI at the beginning of slot $t$ is given by
\begin{equation}
\Delta_i(t) = t - U'_i(t),
\label{eq:aoci}
\end{equation} 
where $U'_i(t) = \min \{ g_{i,s} \mid d_{i,q_i(t)} < d_{i,s} \leq d_{i,n_i(t)} \}$ denotes the generation time of the first successful update received after $q_i(t)$. We next account for the randomness of content changes of the physical
process. Each sensor~$i$ observes a discrete-state process
$X_i(t)\in\mathcal{X}=\{1,\dots,M\}$, modeled as a symmetric Markov chain: in
each slot, the state remains unchanged with probability $1-\varrho_i$ and moves
to each of the other $M-1$ states with probability $\varrho_i/(M-1)$. Updates
are generated at will, so that an update transmitted in slot~$t$ carries
$X_i(t)$.

\textit{Assumption 1:} $0<\varrho_i<(M-1)/M$ for all $i\in\mathcal{N}$.

Let $c_i(t)\in\{0,1\}$ indicate whether an update of sensor~$i$ successfully
received in slot~$t$ carries information different from the previously
received update of that sensor, with $c_i(t)=0$ whenever $u_i(t)=0$. The last
received update of sensor~$i$ was generated at $U_i(t)=t-\delta_i(t)$. Hence
\begin{equation}
\begin{aligned}
\Pr\big(c_i(t)&=1 \,\big|\, u_i(t)=1,\delta_i(t)\big)\\
 &= \Pr\big(X_i(t)\neq X_i(t-\delta_i(t))\big) = 1-p^{(i)}_{\delta_i(t)},
\label{eq:change_prob}
\end{aligned}
\end{equation}
where $p^{(i)}_{\delta}$ is the probability that the state at the end of an
interval of $\delta$ slots equals the state at its beginning. Note that this
includes trajectories in which the state changes and returns, which are
indistinguishable at the DT. For the symmetric chain,
\begin{equation}
p^{(i)}_{\delta} = \frac{1}{M}
   + \Big(1-\frac{1}{M}\Big)\Big(1-\frac{M\varrho_i}{M-1}\Big)^{\delta}.
\label{eq:return_prob}
\end{equation}
Under Assumption~1, $p^{(i)}_{\delta}$ decreases monotonically in $\delta$ from
$1-\varrho_i$ at $\delta=1$ toward $1/M$. Hence, the longer the DT has not
received an update from sensor~$i$, the more likely the next update reveals a
change. This is what makes $\delta_i(t)$ informative for access decisions (see Section~\ref{proposed}). If an update is successfully received 
($a_i(t) = 1$, $u_i(t) = 1$) and the physical state has changed 
($c_i(t) = 1$), $\Delta_i(t)$ resets to one; otherwise, $\Delta_i(t)$
increases by one at each slot. Hence, the evolution of $\Delta_i(t)$ can be expressed as
\begin{equation}
\Delta_i({t+1}) =
\begin{cases}
1, & a_i(t) = 1,\, u_i(t) = 1,\, c_i(t) = 1, \\
\Delta_i(t) + 1, & \text{otherwise}.
\end{cases}
\label{eq:aoci_dynamics}
\end{equation}

AoCI increases whenever
no new content is delivered, including intervals in which the physical process
itself did not change. Hence, AoCI measures how long the DT has been without
new information about the process, rather than whether the DT is
instantaneously desynchronized. A metric that captures such mismatch, such as the Age of
Incorrect Information (AoII)~\cite{maatouk2020aoii}, requires knowledge of the
current state $X_i(t)$, which is unavailable at the BS and the DT before
an update is delivered. AoCI, in contrast, can be computed exactly at both the
DT and the sensor from the reception history. Moreover, unlike AoI, AoCI is not
reduced by redundant deliveries, so a policy minimizing AoCI is not rewarded
for spending harvested energy on updates that leave the DT unchanged.
\section{Problem Formulation and the Proposed Access Method}
\label{proposed}
\subsection{Optimization Problem }
Our objective is to design a centralized AoCI-aware access policy that jointly
minimizes information staleness at the DT and the harvested energy wasted by
the sensor network. In an EH network, energy is replenished intermittently, and
the ampunt of energy that is not spent may be lost once the battery reaches $B_{\max}$.
Spending energy is therefore not costly in itself. Its opportunity cost is
already captured by the energy-causality condition~\eqref{eq:energy_constraint}. What should be avoided is energy spent
on attempts that do not improve the DT, namely collided transmissions and
successful transmissions of unchanged content. We therefore define the
normalized wasted energy of sensor~$i$ in slot~$t$ as
\begin{equation}
\tilde{W}_i(t) = \frac{E\,a_i(t)\,\big[1-u_i(t)\,c_i(t)\big]}{B_{\max}-B_{\min}},
\label{eq:wasted}
\end{equation}
which is nonzero only if sensor~$i$ attempts a transmission that either
collides or delivers no new information. This formulation captures the fundamental
trade-off of the access problem. More frequent attempts increase the
opportunity to deliver physical-state changes and reduce AoCI. However, they
also increase collisions and redundant deliveries, which waste harvested energy
without improving information freshness. Moreover, we introduce a joint energy-AoCI
threshold condition given by
\begin{equation}
(1-\alpha)\widetilde{B}_i(t)
+\alpha\widetilde{\Delta}_i(t)
\geq\tau,
\label{eq:drl_threshold_condition}
\end{equation}
where $\widetilde{B}_i(t)=
\frac{B_i(t)-B_{\min}}{B_{\max}-B_{\min}}$ and $\widetilde{\Delta}_i(t)=
\frac{\min\{\Delta_i(t),\Delta_{\max}\}}
{\Delta_{\max}}.$
Here, $\alpha\in[0,1]$ determines the relative
contribution of energy availability and AoCI,
while $\tau\in[0,1]$ controls the access threshold.
The parameter \(\Delta_{\max}\) defines a reference AoCI scale beyond which sensors receive the maximum age-based eligibility priority. Accordingly, the set of sensors eligible for
channel access in slot $t$ is defined as
\begin{equation}
\begin{aligned}
\mathcal{A}(t)=
\big\{i\in\mathcal{N}:\;&
B_i(t)\geq B_{\min}+E,\\
&(1-\alpha)\widetilde{B}_i(t)
+\alpha\widetilde{\Delta}_i(t)\geq\tau
\big\}.
\end{aligned}
\label{eq:drl_eligible_set}
\end{equation}
Only sensors belonging to $\mathcal{A}(t)$ are allowed to contend for the shared
channel. It is important to note that the joint threshold condition is a design
constraint rather than a property of the optimal solution
of~\eqref{eq:problem}. It restricts the admissible policy space, so the optimal
policy within this restricted space is in general an upper bound on the optimal
cost of the unrestricted problem. In principle, the learning agent could learn
to suppress low-priority sensors by itself. The threshold, however, is
evaluated locally with the exact values of $B_i(t)$ and $\Delta_i(t)$. It thus acts as a decentralized pre-filter that
exploits sensor-side information unavailable to the BS and reduces the
number of contenders in each slot. In this work, $\alpha$ and $\tau$ are selected by an
exhaustive search while jointly learning their values is left for future work.

In each slot, the BS broadcasts an access-probability vector
$\boldsymbol{\rho}(t)=[\rho_1(t),\dots,\rho_N(t)]$, $\rho_i(t)\in[0,1]$, and
sensor~$i$ attempts transmission with probability
\begin{equation}
\pi_i(t) = \boldsymbol{1}\{i \in \mathcal{A}(t)\}\,\rho_i(t),
\label{eq:effective_prob}
\end{equation}
i.e., $a_i(t)\sim\mathrm{Bernoulli}(\pi_i(t))$, independently across sensors.

A natural alternative for a centralized access control at the BS would be deterministic scheduling, i.e., polling a single sensor per
slot, which avoids collisions altogether. However, such deterministic polling may leave the channel idle when the selected sensor is energy-infeasible. In contrast, probabilistic access allows sensors to exploit their locally available energy states without requiring instantaneous battery information at the BS.
Moreover, per-slot addressed polling requires sensor-specific downlink
signaling, which introduces significant overhead for DT applications involving a large number of distributed sensors (e.g., smart city). Probabilistic access lets eligible
sensors contend without per-slot addressing, while the BS shapes the
contention through $\boldsymbol{\rho}(t)$. 

We define the instantaneous network cost as
\begin{equation}
C(t) = \frac{1}{N}\sum_{i=1}^{N}\Big[\omega\,\bar{\Delta}_i(t)
      + (1-\omega)\,\tilde{W}_i(t)\Big],
\label{eq:cost}
\end{equation}
where $\bar{\Delta}_i(t)=\Delta_i(t)/\Delta_{\max}$ is the normalized AoCI and
$\tilde{W}_i(t)$ is the normalized wasted energy defined
in~\eqref{eq:wasted}, and $\omega\in[0,1]$ weights information freshness
against wasted energy. Note that the AoCI term in~\eqref{eq:cost} is not saturated, in contrast to
$\tilde{\Delta}_i(t)$ in~\eqref{eq:drl_threshold_condition}. With a saturated term, the cost
would become insensitive to sensors whose AoCI exceeds $\Delta_{\max}$, and the
learned policy could indefinitely postpone serving them. In the cost,
$\Delta_{\max}$ therefore acts only as a normalization constant, while in the
threshold condition~\eqref{eq:drl_threshold_condition} it defines the age scale beyond which
all sensors receive the maximum AoCI priority.

Let $\mathcal{I}(t)$ denote the information available at
the BS at the beginning of slot~$t$, i.e., the history of reported battery
levels, AoI, and AoCI values, and let $\Pi$ be the set of causal policies that
map $\mathcal{I}(t)$ to $[0,1]^N$. The optimization problem is
\begin{subequations}
\label{eq:problem}
\begin{align}
\underset{\boldsymbol{\rho}\in\Pi}{\text{minimize}}\quad
& \limsup_{T\to\infty}\frac{1}{T}\,
  \mathbb{E}_{\boldsymbol{\rho}}\Bigg[\sum_{t=0}^{T-1} C(t)\Bigg]
  \label{eq:problem_obj}\\
\text{s.t.}\quad
& 0 \le \rho_i(t) \le 1, \quad \forall i,t,
  \label{eq:problem_box}
\end{align}
\end{subequations}
where the expectation is taken with respect to the network dynamics induced by
$\boldsymbol{\rho}$, i.e., the attempts $a_i(t)\sim\mathrm{Bernoulli}(\pi_i(t))$
with $\pi_i(t)$ given by~\eqref{eq:effective_prob}, the battery
dynamics, the AoCI dynamics, and the
energy-harvesting and physical processes. Since sensors outside $\mathcal{A}(t)$
never transmit, the energy-causality condition holds
for every policy in $\Pi$ and does not need to be imposed as an explicit
constraint.

\subsection{Learning-Based Access Policy}
\label{sec:learning}

The optimization problem~\eqref{eq:problem} aims to minimize the long-term
average AoCI and wasted energy. Deriving an optimal policy is challenging for three main reasons. First, information freshness, harvested energy, and channel
contention evolve in a coupled manner. Second, each access decision affects
both the immediate transmission outcomes and the future availability of energy
for status updates. Third, the BS observes neither the current battery
levels nor the current physical states of the sensors. To address these
challenges, we adopt a deep reinforcement learning (DRL) framework using an average-reward actor-critic (ARAC)~\cite{bhatnagar2009nac} in which the
BS learns an adaptive probabilistic access policy. The policy is trained
centrally at the BS and executed through probabilistic random access at
the sensors.

We formulate the access control problem as a partially observable stochastic
decision process. The BS acts as the learning agent, and the EH sensor
network, together with the monitored physical processes, constitutes the environment. At the
beginning of slot~$t$, the BS constructs the observation vector
\begin{equation}
\mathbf{o}(t) = \big[\hat{\mathbf{B}}(t),\, \boldsymbol{\delta}(t),\,
                \boldsymbol{\Delta}(t)\big],
\label{eq:obs}
\end{equation}
where $\hat{\mathbf{B}}(t)$ contains the battery levels reported in the latest
successful updates, and $\boldsymbol{\delta}(t)$ and $\boldsymbol{\Delta}(t)$
contain the AoI and AoCI values of all $N$ sensors, which the BS computes
from its reception history. The observation contains neither the current
battery levels $\mathbf{B}(t)$ nor the current physical states, which makes the
decision process partially observable. Including both AoI and AoCI in
$\mathbf{o}(t)$ provides complementary information for access control. AoCI
captures the time elapsed since the DT last received changed information. AoI
captures the time elapsed since the latest successful update, irrespective of
its content. In fact, $\delta_i(t)$ plays a dual role. It quantifies the
staleness of the reported battery level $\hat{B}_i(t)$. It also determines,
through~\eqref{eq:change_prob}, the probability that the physical state of
sensor~$i$ has changed since its last delivered update. This is important
because the BS cannot observe the physical states before receiving the
corresponding updates.

The action of the learning agent is the vector of broadcast access
probabilities
\begin{equation}
\boldsymbol{\rho}(t) = [\rho_1(t),\dots,\rho_N(t)], \quad \rho_i(t)\in[0,1].
\label{eq:action}
\end{equation}
A straightforward parameterization would map the full observation
$\mathbf{o}(t)\in\mathbb{R}^{3N}$ to $N$ outputs through a single neural
network. In that case, the number of trainable parameters would grow with $N$,
and changes in network size would generally require architectural modifications and retraining. Instead, we exploit the fact that the sensors differ only in their
local state and static parameters, and we adopt a permutation-equivariant
architecture~\cite{zaheer2017deepsets} with parameters shared across sensors.
Let
\begin{equation}
\mathbf{o}_i(t) = \Big[\tfrac{\hat{B}_i(t)}{B_{\max}},\,
 \tfrac{\min\{\delta_i(t),\Delta_{\max}\}}{\Delta_{\max}},\,
 \tfrac{\min\{\Delta_i(t),\Delta_{\max}\}}{\Delta_{\max}}\Big]
\label{eq:local_obs}
\end{equation}
denote the normalized local observation of sensor~$i$.
Clipping $\delta_i(t)$ and $\Delta_i(t)$ in~\eqref{eq:local_obs} only bounds
the network inputs, while the cost~\eqref{eq:cost} uses the unclipped AoCI. The
BS computes a global summary of the network state,
\begin{equation}
\mathbf{m}_{\theta}(t) = \frac{1}{N}\sum_{j=1}^{N}
 h_{\theta}\big(\mathbf{o}_j(t)\big) \in \mathbb{R}^{d},
\label{eq:summary}
\end{equation}
where $h_{\theta}(\cdot)$ is an embedding network. The actor network
$f_{\theta}(\cdot)$, with trainable parameters $\theta$, maps the local
observation and the global summary to a real-valued output,
\begin{equation}
z_i(t) = f_{\theta}\big(\mathbf{o}_i(t),\, \mathbf{m}_{\theta}(t)\big),
\label{eq:actor}
\end{equation}
which is converted into the access probability of sensor~$i$ as
\begin{equation}
\rho_i(t) = \frac{1}{1+\exp[-z_i(t)]}.
\label{eq:sigmoid}
\end{equation}
The same networks $h_{\theta}$ and $f_{\theta}$ are applied to all sensors, so
the number of parameters is independent of $N$. The summary
$\mathbf{m}_{\theta}(t)$ conveys the overall contention level to each
sensor's access probability. This contention level is the main source of
coupling among sensors on the collision channel.

After receiving $\boldsymbol{\rho}(t)$, each sensor evaluates the eligibility
condition in~\eqref{eq:drl_eligible_set} locally and attempts transmission with
probability $\pi_i(t)$. Ineligible sensors therefore refrain from transmitting
regardless of $\rho_i(t)$. The BS does not need to know $\mathcal{A}(t)$:
the actor learns how the broadcast probabilities translate into contention
through the induced eligibility process. The resulting transmission outcomes
determine the evolution of the battery levels, AoI, and AoCI according to the
system dynamics in Section~II, as well as the network cost $C(t)$
in~\eqref{eq:cost}.

The learning objective is to find the actor parameters that minimize the
long-term average network cost,
\begin{equation}
\theta^{*} \in \arg\min_{\theta}\ \limsup_{T\to\infty}\frac{1}{T}\,
 \mathbb{E}_{\theta}\Bigg[\sum_{t=0}^{T-1} C(t)\Bigg],
\label{eq:learning_obj}
\end{equation}
which is equivalent to maximizing the long-term average reward
$R(t)=-C(t)$. The minimization is over the class of policies representable
by~\eqref{eq:summary}--\eqref{eq:sigmoid}, which is a subset of $\Pi$
in~\eqref{eq:problem}.

To solve~\eqref{eq:learning_obj}, we employ an actor-critic architecture. The
actor determines the access probabilities, while a critic evaluates their
long-term consequences for information freshness and wasted energy. The critic
uses the same permutation-equivariant structure as the actor (see
Section~\ref{sec:arac}). During training, the actor and the critic are updated
from the observed transitions to reduce the long-term average cost. Once
trained, the policy can be executed in two ways. In centralized execution, the
BS computes and broadcasts $\boldsymbol{\rho}(t)$. In distributed
execution, the BS broadcasts only the summary $\mathbf{m}_{\theta}(t)$,
and each sensor computes its own $\rho_i(t)$ locally (see
Section~\ref{sec:arac}). In both cases, each sensor only needs to evaluate the
lightweight eligibility test~\eqref{eq:drl_eligible_set} using its locally available
battery level and AoCI. It does not need to know the states of the other
sensors or the contention level.

\subsection{Average-Reward Actor-Critic Training}
\label{sec:arac}

We solve~\eqref{eq:learning_obj} with an ARAC
algorithm, which optimizes the long-term average cost
directly rather than a discounted surrogate.

\textit{Policy:} Given the network state $\mathbf{s}(t)$, which determines
$\mathcal{A}(t)$, the actor induces the stochastic policy
\begin{equation}
g_{\theta}\big(\mathbf{a}(t)\,|\,\mathbf{s}(t)\big)
 = \prod_{i\in\mathcal{A}(t)} \rho_i(t)^{a_i(t)}\big(1-\rho_i(t)\big)^{1-a_i(t)},
\label{eq:policy}
\end{equation}
with $a_i(t)=0$ for $i\notin\mathcal{A}(t)$. From~\eqref{eq:sigmoid}, the score function takes the closed
form $\nabla_{\theta}\log g_{\theta}=\sum_{i\in\mathcal{A}(t)}
(a_i(t)-\rho_i(t))\nabla_{\theta}z_i(t)$.

\textit{Critic:} Since the cost is additive, $C(t)=\frac{1}{N}\sum_i l_i(t)$
with $l_i(t)=\omega\bar{\Delta}_i(t)+(1-\omega)\tilde{W}_i(t)$, the
differential value function is approximated as
$V_{\psi}(\mathbf{o}(t))=\frac{1}{N}\sum_i v_{\psi}(\mathbf{o}_i(t),
\mathbf{m}_{\psi}(t))$, where $v_{\psi}$ is shared across sensors and
$\mathbf{m}_{\psi}(t)$ is a summary constructed as in~\eqref{eq:summary}. With
$\hat{\bar{l}}_i(t)$ denoting the running estimate of the average cost of
sensor~$i$, the local temporal-difference (TD) error is
\begin{equation}
e_{i,t} = l_i(t) - \hat{\bar{l}}_i(t)
 + v_{\psi}\big(\mathbf{o}_i(t\!+\!1),\mathbf{m}_{\psi}(t\!+\!1)\big)
 - v_{\psi}\big(\mathbf{o}_i(t),\mathbf{m}_{\psi}(t)\big),
\label{eq:local_td}
\end{equation}
and the network-level TD error is $e_t=\frac{1}{N}\sum_i e_{i,t}$.

\textit{Updates:} The parameters are updated as
\begin{align}
\hat{\bar{l}}_i(t+1) &= \hat{\bar{l}}_i(t) + \beta_{\bar{C}}\, e_{i,t},
 \label{eq:avg_update}\\
\psi_{t+1} &= \psi_t + \frac{\beta_V}{N}\sum_{i=1}^{N} e_{i,t}\,
 \nabla_{\psi} v_{\psi_t}\big(\mathbf{o}_i(t),\mathbf{m}_{\psi_t}(t)\big),
 \label{eq:critic_update}\\
\theta_{t+1} &= \theta_t - \beta_{\pi} \sum_{i\in\mathcal{A}(t)}
 e_{i,t}\,\big(a_i(t)-\rho_i(t)\big)\,\nabla_{\theta} z_i(t),
 \label{eq:actor_update}
\end{align}
where $\beta_{\bar{C}}$, $\beta_V$, and $\beta_{\pi}$ are step sizes. Using
$e_t$ instead of $e_{i,t}$ in~\eqref{eq:actor_update} gives the standard
actor-critic update, but its gradient variance grows with $N$, since a single
scalar multiplies $N$ score terms. The local TD error is employed to reduce this variance at
the cost of neglecting the effect of $a_i(t)$ on other sensors' costs. This
effect is only partly lost: colliding sensors each incur their own wasted
energy in~\eqref{eq:wasted}, and the remaining coupling enters through the
global summaries. Under partial observability, the proposed actor implements a memoryless observation-based policy rather than a general history-dependent policy. Consequently, the learned solution represents a computationally tractable approximation to the optimization problem in~\eqref{eq:problem}.

\textit{Training and convergence:} The average-cost setting is a continuing
task. Training therefore runs on a single long trajectory that is split into
segments of $L$ slots for monitoring only. The network state is never treated
as terminal, so the TD error always bootstraps with the next observation.
Training terminates when the change in the moving-average cost remains below $\epsilon$
over $K$ consecutive segments. The full network state needed to compute
$c_i(t)$ is available in the simulator, whereas execution requires only the
BS observation. Following the two-timescale actor–critic principle in~\cite{bhatnagar2009nac}, the critic is updated on a faster timescale than the actor. Owing to partial observability, nonlinear function approximation, and the use of sensor-specific TD errors, formal convergence guarantees are not established in this work. Instead, training convergence is assessed empirically using the moving-average network cost.

\textit{Signaling overhead:} Broadcasting $\boldsymbol{\rho}(t)$ with $b$-bit
quantization costs $Nb$ bits per slot. Because the actor is shared and each
sensor knows its own $\mathbf{o}_i(t)$ exactly, the BS can instead
broadcast only $\mathbf{m}_{\theta}(t)$, and each sensor computes
$\rho_i(t)$ locally via~\eqref{eq:actor}--\eqref{eq:sigmoid}. This yields
identical access probabilities at a cost of $db$ bits per slot, independent of
$N$, together with a local forward pass through a lightweight neural network at each eligible sensor.
\begin{table}[t]
\centering
\caption{Simulation parameters}
\label{tab:params}
\renewcommand{\arraystretch}{1.08}
\setlength{\tabcolsep}{6pt}
\begin{tabular}{|l|l|}
\hline
\textbf{Parameter} & \textbf{Value} \\
\hline
Harvesting probability $\eta$ & $0.05$ \\
Battery capacity / reserve $B_{\max}/B_{\min}$ & $20/2$ units \\
Change rate $\varrho$ & $0.4$\\
Number of states $M$ & $10$ \\
Transmission Energy $E$ & $1$ energy unit\\
AoCI normalization  $\Delta_{\max}$ & $50$ slots \\
Cost weight $\omega$ & $0.8$ \\
Threshold parameters $(\alpha^{*},\tau^{*})$ & $(0.5,0.3)$\\
\hline
\end{tabular}
\end{table}
\section{Results and Discussion}
\label{results}
We evaluate the proposed scheme in a DT network of $N$ EH sensors sharing a
collision channel. Unless otherwise stated, the simulation parameters listed in Table~\ref{tab:params} are adopted. The physical process of each sensor follows
the symmetric $M$-state Markov chain of Section~II-B. Training is performed on a
single continuing trajectory as described in Section~\ref{sec:arac}. All
schemes are evaluated over $10^5$ slots, and the results are
averaged over $10$ independent runs with different random seeds. We compare the proposed scheme with the AoI-threshold slotted ALOHA approach (AT-ALOHA) presented in~\cite{bench}. In AT-ALOHA, an energy-feasible
sensor transmits with probability $p$ once its AoI exceeds a threshold $\Gamma$, and remains silent otherwise. For a fair comparison, $(\Gamma,p)$ are optimized by exhaustive search for each network configuration.

\begin{figure}[t]
\centering
\includegraphics[width=0.4\textwidth]{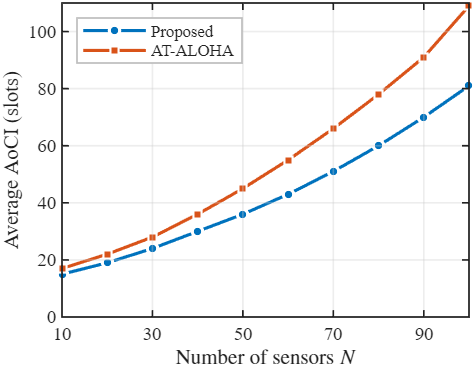}
\caption{Average AoCI comparison versus the number of sensors $N$ for $\varrho=0.4$.}
\label{fig:vs_N}
\end{figure}

Fig.~\ref{fig:vs_N} illustrates the impact of network size on the average AoCI of the considered schemes. For small networks ($N\leq30$), both schemes exhibit comparable performance, as update opportunities are primarily constrained by energy availability rather than channel contention. As the network size increases, the fixed access probability of AT-ALOHA limits its ability to accommodate fluctuations in the number of eligible sensors, resulting in increased contention and prolonged AoCI. In contrast, the proposed scheme dynamically adjusts the access probabilities based on network-wide contention information captured by the global summary representation $\mathbf{m}_{\theta}(t)$. Consequently, the performance gap widens with increasing network size, reaching a $26.4\%$  reduction in average AoCI at $N=100$. These results demonstrate the scalability of the proposed framework and its effectiveness in mitigating multi-user contention without requiring instantaneous knowledge of the sensors' energy states at the BS.

\begin{figure}[t]
\centering
\includegraphics[width=0.4\textwidth]{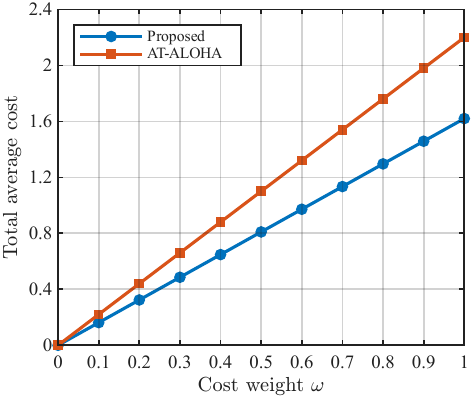}
\caption{Achieved long-term average network cost versus the cost weight $\omega$ for $N=100$ and $\varrho=0.4$.}
\label{cost}
\end{figure}
Fig.~\ref{cost} compares the achieved long-term average network cost of the two schemes under different values of the cost weight $\omega$. At $\omega=0$, the minimum cost is attained by suppressing transmission attempts, as information staleness is not penalized. As $\omega$ increases, greater emphasis is placed on information freshness relative to wasted energy, leading to an increase in the achieved average cost. Nevertheless, the proposed scheme consistently achieves a lower cost for $\omega>0$, with a widening performance gap as AoCI minimization becomes increasingly dominant. This improvement highlights the ability of the proposed framework to balance the delivery of informative updates against the energy wasted on collided and redundant transmissions. The results demonstrate the effectiveness of the proposed joint optimization framework across different operating priorities, ranging from energy conservation to information freshness.

\begin{figure}[t]
\centering
\includegraphics[width=0.5\textwidth]{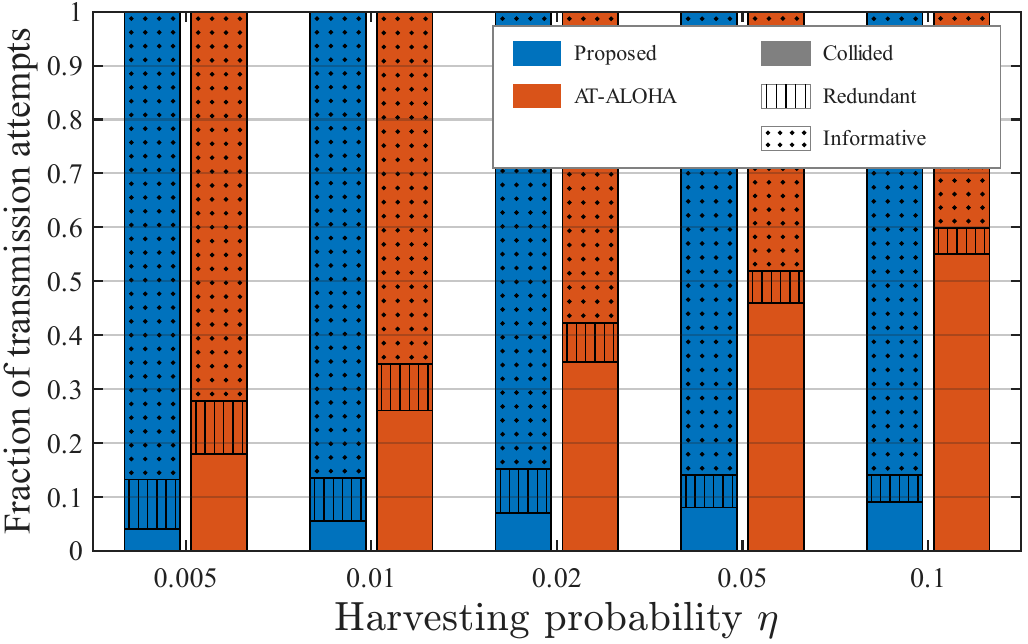}
\caption{Fractions of collided, redundant, and informative transmission attempts versus harvesting probability $\eta$.}
\label{energy}
\end{figure}
To assess the energy utilization efficiency of the proposed scheme, Fig.~\ref{energy} shows the fractions of collided, redundant, and informative transmission attempts versus $\eta$. In the energy-scarce regime ($\eta \leq 0.01$), limited energy availability alleviates contention, while long intervals between successful updates cause the conditional redundancy probability to approach its theoretical lower bound of $1/M$ (see~\eqref{eq:return_prob}). 
As $\eta$ increases, the collision fraction of AT-ALOHA increases substantially, whereas the proposed scheme mitigates contention through adaptive access probabilities and maintains a substantially higher fraction of informative transmissions. Specifically, the proposed scheme maintains the fraction of informative transmissions above $80\%$ across the considered harvesting conditions, whereas that of AT-ALOHA decreases to approximately $40\%$ at $\eta=0.1$. This highlights the benefit of jointly exploiting content awareness, energy availability, and contention information to improve the utilization of harvested energy.

\section{Conclusion}
\label{sec:conclusions}
This paper proposed an AoCI-aware random-access framework for energy-harvesting sensor networks supporting DT synchronization. The framework jointly accounts for information staleness and energy wasted on collided or redundant transmissions by combining local energy–AoCI eligibility decisions with adaptive, BS-coordinated access probabilities. An average-reward actor–critic algorithm employing a permutation-equivariant architecture enables scalable access control under partial network-state observability. Numerical results demonstrate the effectiveness of the proposed framework in improving information freshness and harvested energy utilization, particularly under increasing multi-user contention. Future work will investigate the joint learning of eligibility thresholds and access probabilities and extend the framework to realistic wireless channels with fading, interference, and imperfect feedback.

	\bibliographystyle{IEEEtran}
\bibliography{mybib}
	
\end{document}